\documentclass{xdenovo-report}
\reporttitle{DeltaCell: molecular screening\\guided by cell-state transitions}
\reportshorttitle{DeltaCell}
\reportauthors{Finn Chen, Mingyu Li\correspondingmark, Hengnan Zhang\correspondingmark}
\reportaffiliation{XDeNovo Labs}
\reportdate{29 October 2026}
\reportversion{1.0}
\reportinstitutions{%
  \institutionlogo{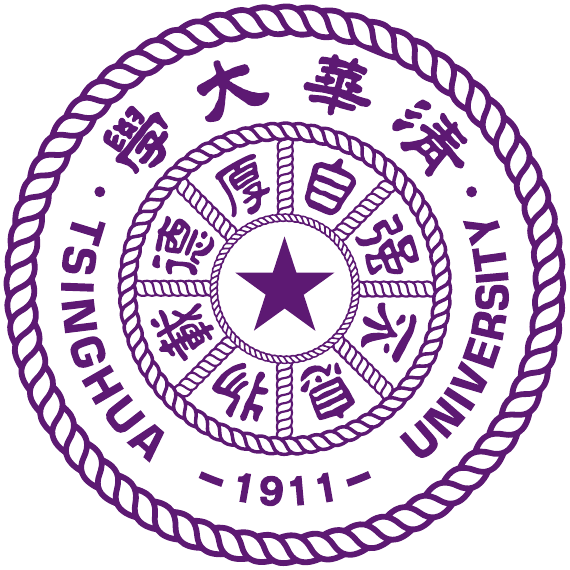}\hspace{4mm}%
  \institutionlogo{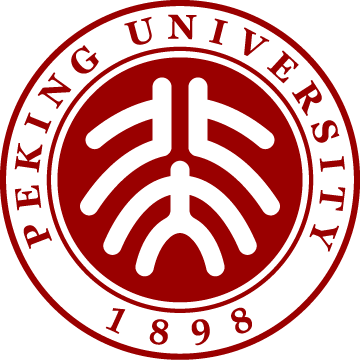}\hspace{4mm}%
  \institutionlogo{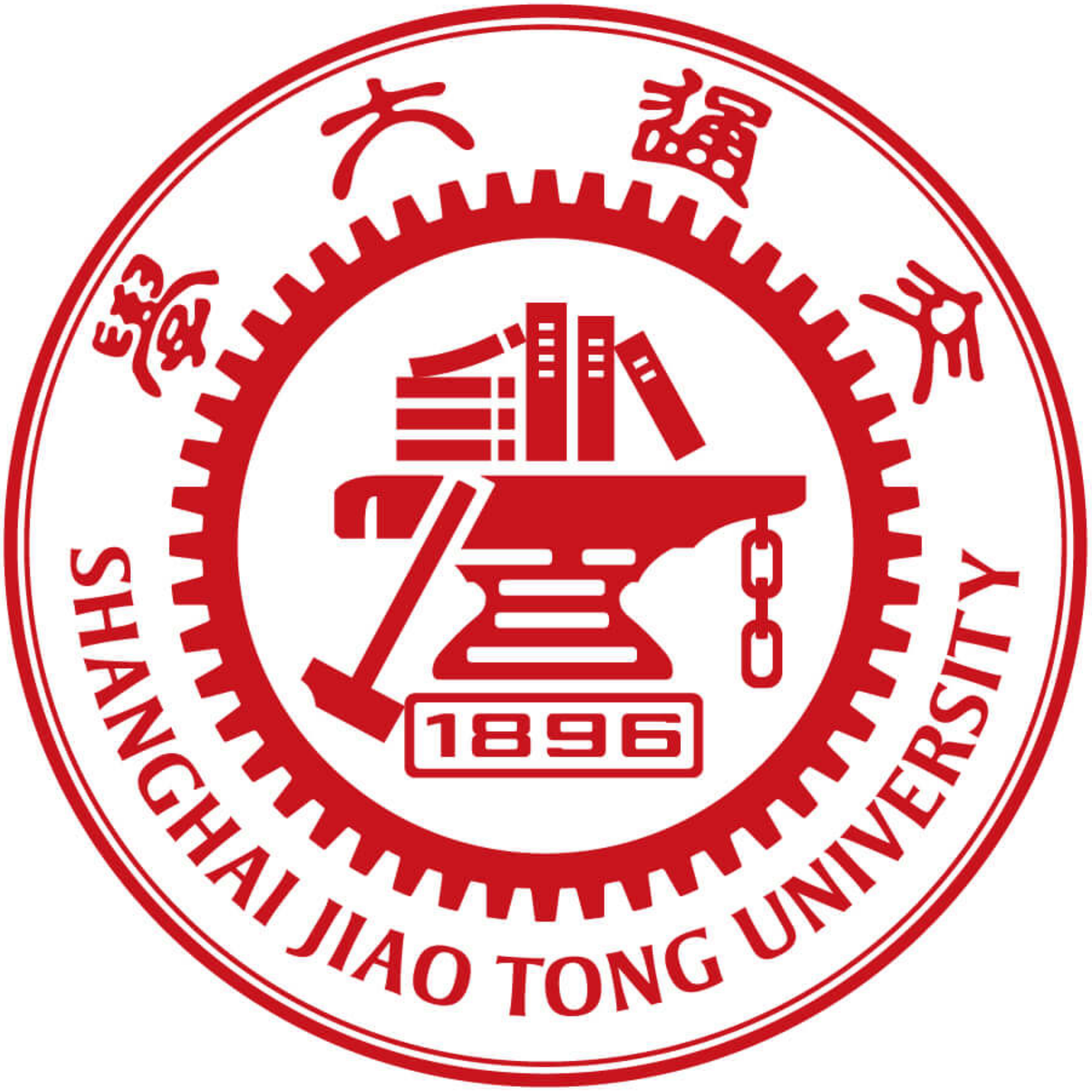}}
\begin{document}
\makereporttitle
\begin{abstract}
DeltaCell ranks candidate molecules by their compatibility with a desired change in cell state. Given transcriptomic profiles of source and target populations, it can screen existing libraries or compounds proposed by external design tools without requiring a known molecular target. We tested whether DeltaCell could recover the compound that induced an observed transition in Tahoe100M, L1000 and D-spin. We grouped queries by whether the compound and the cellular background were represented in training. On Tahoe100M, the mean reciprocal rank (MRR) for training-supported compounds in held-out backgrounds was 0.8324, compared with 0.0241 for random ranking. For unseen compounds, both bootstrap intervals included the random expectation. On L1000, MRR exceeded the random expectation for both training-supported and unseen compounds in represented and held-out backgrounds. The immune-adapted model for D-spin achieved MRRs of 0.1633, 0.1027 and 0.1843 for supported compounds in represented, held-out myeloid and held-out NK backgrounds, respectively. Among the methods compared in the tables, DeltaCell had the highest MRR for unseen compounds and across D-spin contexts. DrugReflector led for supported compounds on Tahoe100M and L1000.

\end{abstract}
\section{Introduction}
Drug discovery teams can propose more molecules than they can test in cellular assays. Large-library virtual screening, exemplified by DrugCLIP, and generative design approaches such as ED2Mol and UniMoMo expand the chemical space available for investigation \cite{Jia2026DrugCLIP,Li2025ED2Mol,Kong2025UniMoMo}. Choosing which molecules to test first depends on the desired cellular response. \textbf{DeltaCell uses that response to rank the available candidates.}

A screening campaign can aim to move a cell population from one state to another before a molecular target is known. Phenotypic discovery lets the desired cellular outcome guide compound selection before the mechanism is resolved \cite{Swinney2011Discovery,DeMeo2025DrugReflector}. Transcriptomic profiles describe both populations, and perturbation atlases link observed transitions to known interventions. The Connectivity Map showed that transcriptional responses can connect small molecules, genes and disease-associated signatures \cite{Lamb2006ConnectivityMap}, L1000 extended this across compounds and cellular backgrounds \cite{Subramanian2017L1000}, and Tahoe100M and the D-SPIN perturbation data describe responses in single-cell populations and primary immune cells \cite{Zhang2025Tahoe,Jiang2026DSPIN}. These data allow us to test whether a measured transition identifies the compound that induced it.

Forward models predict how a specified intervention changes cellular measurements. Examples include GEARS for genetic perturbations, CellOT for population responses, State and MAP across contexts or compounds, and X-Cell, UniPert-G2CP, PrePR-CT, XPert and Conditional Monge Gap across cellular contexts, doses and perturbation types \cite{Roohani2024GEARS,Bunne2023CellOT,Adduri2026State,Feng2026MAP,Wang2026XCell,Li2026UniPert,Alsulami2026PrePR,Guo2026XPert,Driessen2026CMonge}.

Phenotype-driven screening reverses the task. Given an observed or desired response, it ranks candidate interventions. DrugReflector prioritizes phenotype-modulating compounds from transcriptomic information, and GPS predicts compound-induced expression features for screening and molecular optimization \cite{DeMeo2025DrugReflector,Xing2026GPS}. Image-based methods align cellular morphology with molecular structure or perturbation descriptions \cite{SanchezFernandez2023CLOOME,Fradkin2024MolPhenix,Lu2025CellCLIP}, and RNA fingerprinting and CellNavi relate responses to perturbation dictionaries or predict genes directing cellular transitions \cite{Grabski2026Fingerprint,Wang2025CellNavi}. DeltaCell ranks supplied small molecules from an ordered pair of transcriptomic populations.

The source population supplies the biological context: a target state alone does not specify the starting state, and the same compound can elicit different responses in different backgrounds. Evaluation must therefore separate molecular novelty from cellular novelty, and recent perturbation benchmarks show that scenarios, comparison methods and metric definitions determine what a generalization claim means \cite{Wei2026Benchmark,Vinas2026Systema,AhlmannEltze2025Baselines}. A compound may have training support or lie outside a platform-specific training vocabulary; independently, a background may be represented or held out. Recovering a familiar intervention in a new background tests contextual transfer, whereas recovering an unseen compound tests generalization beyond supported molecular identities. Library size and eligibility also set how difficult a given rank is to achieve.

We evaluated DeltaCell on Tahoe100M, L1000 and D-spin using separate libraries for training-supported and unseen compounds. Within each stratum, we compared methods using the same candidate library. We also consider how the resulting rankings could inform target hypotheses, a separate task that we did not evaluate.

\section{From population transitions to molecular rankings}
DeltaCell takes three inputs: \textbf{transcriptomic profiles of a source population, profiles of a target population, and a supplied candidate library.} The ordered source-to-target contrast defines the requested change; DeltaCell returns candidates ranked by compatibility with that query (Fig. 1). The source need not be an untreated control, and reversing source and target defines a different request. Candidates are ranked at the level of parent molecules, and a concentration need not be specified. The interface accommodates cell-line profiles and primary immune-cell populations, with separate model instances for the measurement settings evaluated here.

In a screening workflow, the user specifies the cellular objective and the candidate pool, then selects a leading fraction of the ranking for follow-up. The pool can be an existing compound collection or a set of structures proposed by an external design system; molecular generation remains upstream of DeltaCell. DeltaCell thus applies a cell-state criterion to supplied chemical candidates and produces a prioritized list. Neither a known target nor a measured response profile for every candidate is required as a query input.

For each retrospective query, we withheld the identity of the compound that induced the measured transition and recorded its rank among all eligible molecules in the candidate library. This tests whether the cellular response contains information useful for molecular recovery. The figures and tables assess this ranking task; a prospective campaign with newly generated compounds is a separate validation step. Internal model architecture and training recipes are outside the scope of this report.

\clearpage
\begin{center}\includegraphics[width=170mm]{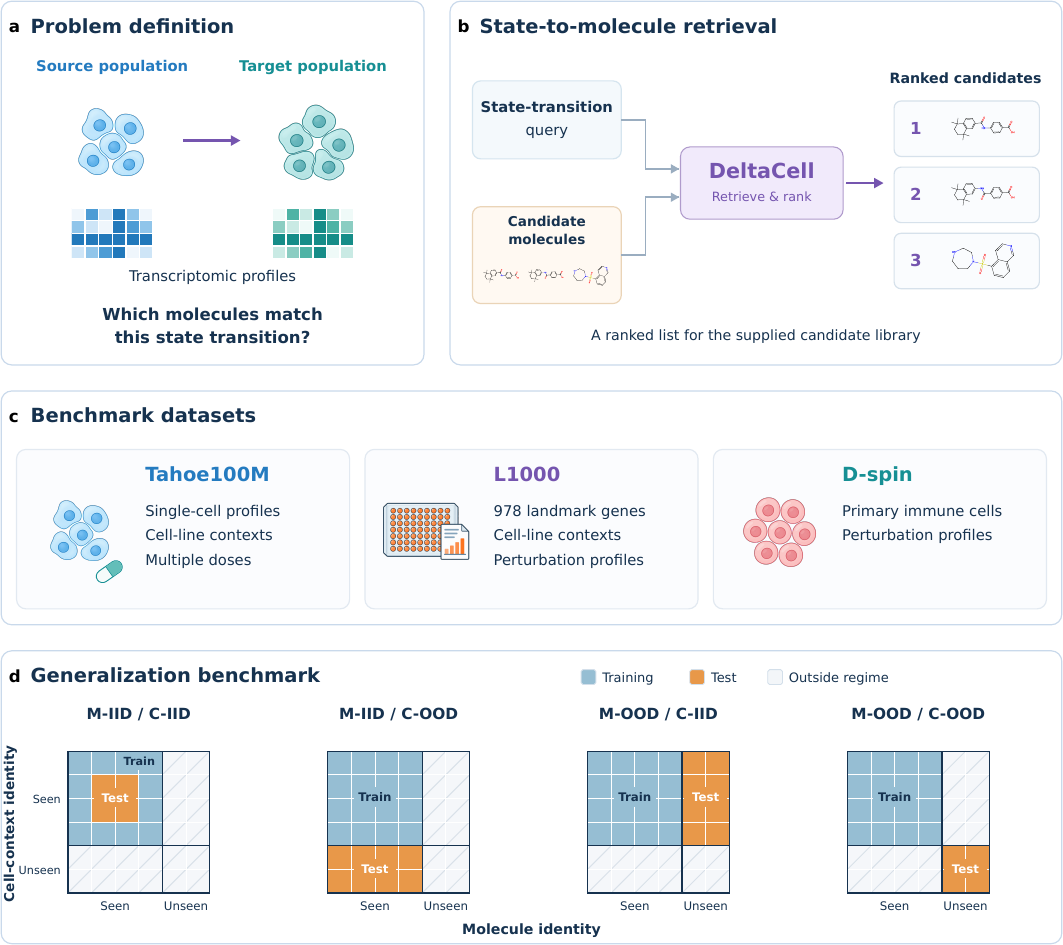}\end{center}
\reportcaption{figure}{DeltaCell retrieves molecules from population transitions. (a) Source and target populations define the transcriptomic query. (b) DeltaCell ranks a supplied candidate library; structures and list positions are illustrative. (c) The benchmark covers Tahoe100M single-cell profiles, L1000 landmark-expression profiles and D-spin immune-cell perturbations. (d) Molecular exposure and cellular context define four conceptual evaluation settings. Blue and orange cells denote training and evaluation categories; hatched cells are outside the illustrated setting. Grids indicate categories, not sample counts.}

\setlength{\parskip}{0pt}
\section{Benchmark design}
\subsection{Datasets and evaluation libraries}
Tahoe100M supplies single-cell perturbation profiles across cell-line backgrounds \cite{Zhang2025Tahoe}. Its evaluated candidate libraries contain 254 training-supported and 100 unseen compounds. The reported strata are supported compounds in held-out backgrounds and unseen compounds in represented or held-out backgrounds. L1000 supplies perturbation profiles measured over 978 landmark genes \cite{Subramanian2017L1000}, with libraries of 6,306 training-supported and 2,758 unseen compounds and all four exposure/context strata. D-spin supplies primary immune-cell perturbation profiles \cite{Jiang2026DSPIN}. Its libraries contain 334 training-supported and 143 unseen compounds; represented backgrounds and two held-out contexts, myeloid and NK cells under CD3/CD28 stimulation, are shown separately. These counts describe the evaluated parent-compound libraries, not the full sizes of the source atlases.

Each platform uses its fixed held-out evaluation cohort. These cohorts had been accessed in earlier benchmark rounds; exposure-separated banks were subsequently defined from saved outputs using shared exposure metadata. M-seen (training-supported) and M-unseen (outside the platform-specific training vocabulary) are ranked separately. C-IID and C-OOD identify represented and held-out backgrounds. Exposure refers to platform-specific fitting, not verified absence from every upstream resource. Results use separate platform-specific instances, including an immune-adapted D-spin instance, rather than zero-shot transfer of one model across platforms.

\subsection{Four modes of retrieval generalization}
\textbf{Represented molecule, represented background (M-seen/C-IID).} Recovery within the supported molecular and cellular domain.

\textbf{Represented molecule, held-out background (M-seen/C-OOD).} Recognition of a familiar intervention through its response in a new cellular context.

\textbf{Unseen molecule, represented background (M-unseen/C-IID).} Molecular generalization beyond the platform-specific training vocabulary in a familiar context.

\textbf{Unseen molecule, held-out background (M-unseen/C-OOD).} Joint molecular and cellular generalization. Each platform reports its available strata, with library-specific random references.

\subsection{Ranking metrics and aggregation}
We report mean reciprocal rank (MRR), relative rank percentile (RRP) and top-1\% retrieval. With rank 1 indicating the leading candidate, MRR averages the reciprocal of the true compound's rank. RRP is (N - rank)/(N - 1), where N is the candidate count; larger values indicate better retrieval. Top-1\% retrieval uses the first ceil(0.01N) candidates. Exact score ties use midranks for MRR and RRP, and fractional inclusion at the top-1\% boundary.

Random references are exact uniform-ranking expectations for each library: H(N)/N for MRR, 0.5 for RRP and ceil(0.01N)/N for top-1\% retrieval, where H(N) is the Nth harmonic number. MRRs from libraries of different sizes should therefore be read against their own reference. Conditions are averaged within dose/time groups and compound–background pairs, then across compounds, backgrounds and the three fitted seeds (17, 29 and 43) with equal weighting at each level. The plotted seed range describes variation across fitted models. Tables 1–3 also report query counts and existing simultaneous 95\% intervals for DeltaCell MRR, obtained from 10,000 connectivity-cluster bootstrap draws with a platform-wide max-|T| correction; contexts and fitted models are fixed. MRR emphasizes the earliest ranks, RRP summarizes position within the full library, and top-1\% retrieval measures recovery at a fixed fractional screening budget; together they distinguish broad ranking gains from early recovery.

\subsection{Comparison scope and visual summaries}
We evaluated STATE and MAP on Tahoe100M and DrugReflector and GPS on all three platforms \cite{Adduri2026State,Feng2026MAP,DeMeo2025DrugReflector,Xing2026GPS}. CellNavi-style additionally uses the same Tahoe split and 254 training-supported candidates, with a centre-derived pseudo-cell adaptation and two fixed query draws \cite{Wang2025CellNavi}. Its three frozen models are evaluated without refitting; seed 17 reached the training-epoch limit. All comparisons share the evaluation libraries within each stratum. DrugReflector ranks only training-supported compounds, so its unseen strata are marked unavailable, not zero. GPS was refitted within the frozen training partition using its published response-profile learning and enrichment-based ranking workflow, and the D-spin comparison uses an explicitly defined single-cell input adaptation. The tables show task-adapted published methods and omit the expression–fingerprint, nearest-neighbour and centroid baselines from the same benchmark. The expression–fingerprint baseline had similar MRR to DeltaCell for supported compounds on Tahoe100M and higher MRR in all four L1000 strata and in two of three D-spin contexts for unseen compounds. These comparisons therefore support claims only about the methods shown.

\clearpage
\begin{center}\includegraphics[width=170mm]{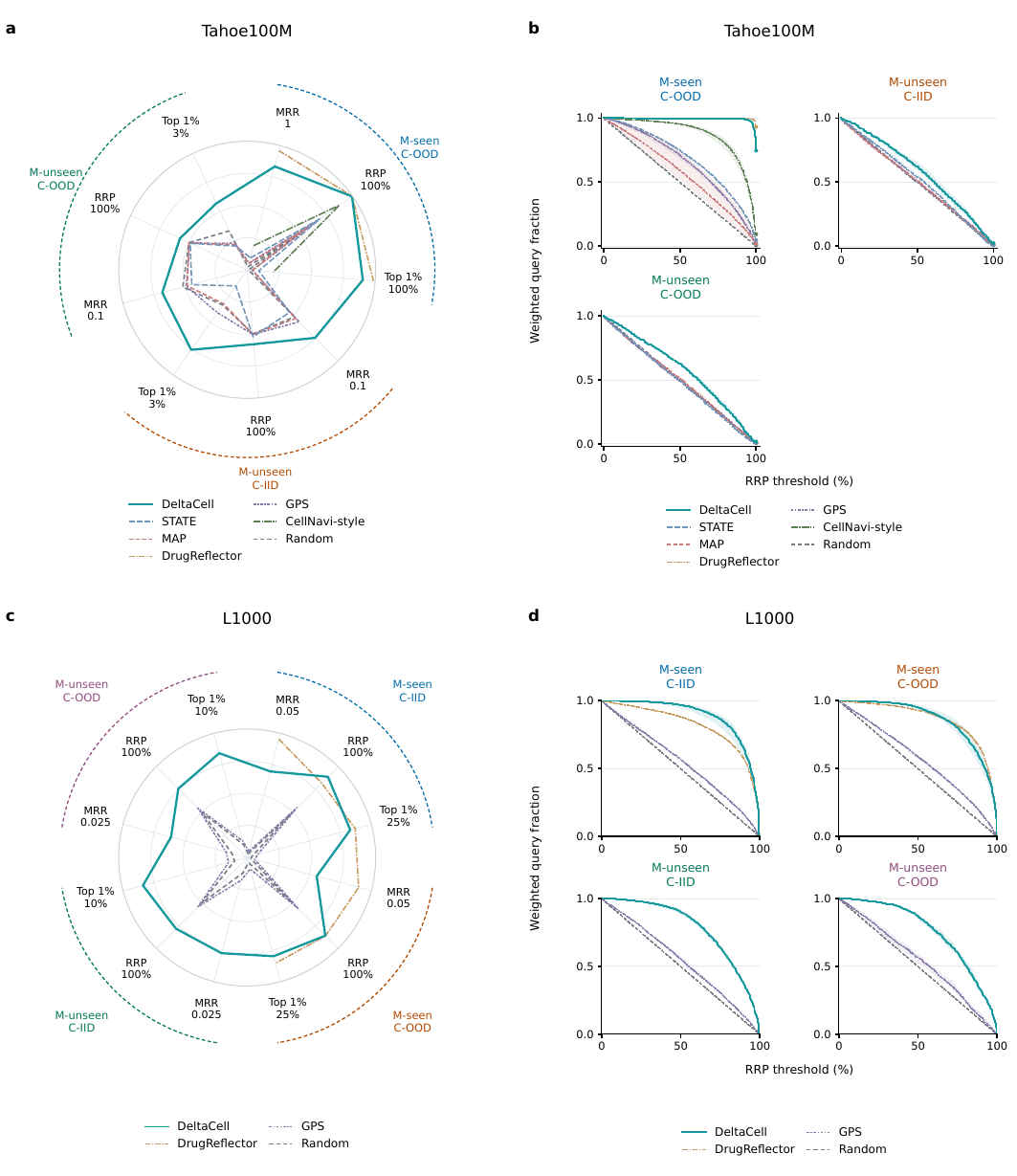}\end{center}
\reportcaption{figure}{Molecular retrieval across compound exposure and cellular contexts. (a,c) MRR, RRP and top-1\% retrieval for Tahoe100M and L1000, respectively. Spokes start at zero and use the printed maxima; rings mark quarters of each range. (b,d) Weighted fractions of queries meeting each RRP threshold; lines show means and shading the range of three fitted seeds. These are rank-distribution curves. Training-supported and unseen libraries contain 254/100 compounds in Tahoe100M and 6,306/2,758 in L1000. Unsupported method/stratum combinations are omitted. Numeric values are given in Tables 1 and 2. Radar polygon area is not an aggregate score. CellNavi-style denotes a centre-derived pseudo-cell adaptation of the CellNavi encoder, evaluated in the same training-supported compound library; unseen-compound retrieval is unsupported.}
\clearpage
\section{Results}
\subsection{Tahoe100M: recovering known interventions across cellular backgrounds}
\textbf{DeltaCell strongly prioritizes training-supported compounds from responses in held-out cell-line backgrounds} (Fig. 2a,b; Table 1). MRR is 0.8324, RRP is 0.9955, and 90.32\% of queries recover the compound within the top 1\% of the 254-compound library. The MRR is 34.6 times the library-specific random expectation. DeltaCell exceeds STATE, MAP, GPS and CellNavi-style on all three metrics; DrugReflector is higher on all three, with an MRR of 0.9589.

For unseen compounds, DeltaCell reaches MRRs of 0.0748 and 0.0684 in represented and held-out backgrounds, respectively, against a random expectation of 0.0519. Both point estimates exceeded those of the other methods shown, but both simultaneous bootstrap intervals included the random expectation. The clearest evidence on Tahoe100M therefore concerns recovery of familiar compounds in new cellular backgrounds.

\vspace{3mm}
\reportcaption{table}{Tahoe100M retrieval performance. Original values underlying Figure 2a.}
\begin{center}\small\renewcommand{\arraystretch}{1.09}\begin{tabular*}{\textwidth}{@{\extracolsep{\fill}}lrrr}\toprule Method & MRR & RRP & Top 1\% (\%) \\ \midrule
\multicolumn{4}{@{}l}{\textbf{M-seen / C-OOD}; N = 254; queries = 6,096} \\[2pt]
DeltaCell & \underline{0.8324} & \underline{0.9955} & \underline{90.32} \\
STATE & 0.0957 & 0.6897 & 9.07 \\
MAP & 0.0497 & 0.5699 & 4.04 \\
DrugReflector & \textbf{0.9589} & \textbf{0.9974} & \textbf{98.55} \\
GPS & 0.0553 & 0.6517 & 4.15 \\
CellNavi-style & 0.1950 & 0.8759 & 20.37 \\
Random & 0.0241 & 0.5000 & 1.18 \\
\addlinespace[4pt]
\multicolumn{4}{@{}l}{\textbf{M-unseen / C-IID}; N = 100; queries = 5,386} \\[2pt]
DeltaCell & \textbf{0.0748} & \textbf{0.5811} & \textbf{2.28} \\
STATE & 0.0467 & \underline{0.5221} & 0.46 \\
MAP & 0.0534 & 0.5032 & 0.97 \\
DrugReflector & --- & --- & --- \\
GPS & \underline{0.0572} & 0.5049 & \underline{1.22} \\
CellNavi-style & --- & --- & --- \\
Random & 0.0519 & 0.5000 & 1.00 \\
\addlinespace[4pt]
\multicolumn{4}{@{}l}{\textbf{M-unseen / C-OOD}; N = 100; queries = 1,234} \\[2pt]
DeltaCell & \textbf{0.0684} & \textbf{0.5775} & \textbf{1.71} \\
STATE & 0.0446 & 0.4891 & 0.61 \\
MAP & 0.0483 & \underline{0.4996} & 0.64 \\
DrugReflector & --- & --- & --- \\
GPS & \underline{0.0492} & 0.4929 & \underline{0.69} \\
CellNavi-style & --- & --- & --- \\
Random & 0.0519 & 0.5000 & 1.00 \\
\addlinespace[4pt]
\bottomrule\end{tabular*}\end{center}
\reporttablenote{MRR and RRP use their original 0--1 scales; top-1\% retrieval is a percentage. N is the number of candidates. Query counts are per fitted seed, not independent biological replicates. Random denotes the exact expectation for the stated library. Bold and underline mark the highest and second-highest unrounded point estimates among displayed methods (random excluded); exact ties share a rank. They do not denote significance. Dashes mark unsupported combinations.

\textbf{DeltaCell uncertainty.} Previously computed simultaneous 95\% bootstrap intervals for MRR, in stratum order: 0.8105--0.8542; 0.0283--0.1213; 0.0269--0.1099. These intervals are conditional on the fixed contexts and fitted models; they are distinct from the seed ranges plotted in the figures.}
\clearpage
\subsection{L1000: retrieval across molecular exposure and cellular context}
\textbf{On L1000, DeltaCell's MRR exceeded the random expectation in all four strata} (Fig. 2c,d; Table 2). For training-supported compounds, MRR is 0.0347 in represented backgrounds and 0.0280 in held-out backgrounds, compared with 0.0015 for random ranking. Corresponding top-1\% retrieval rates are 20.75\% and 19.87\%. DrugReflector has higher MRR and top-1\% retrieval in both supported-compound strata and higher RRP in held-out backgrounds; DeltaCell has higher RRP in represented backgrounds.

For unseen compounds, DeltaCell achieved MRRs of 0.0193 in represented backgrounds and 0.0153 in held-out backgrounds. Both exceeded the random expectation of 0.0031 and the corresponding GPS estimates. RRP was 0.7829 in represented backgrounds and 0.7576 in held-out backgrounds. Top-1\% retrieval was 8.40\% in both settings. The simultaneous bootstrap intervals exclude the library-specific random expectation in all four strata. L1000 therefore provides evidence for retrieval beyond the platform-specific molecular training vocabulary as well as across cellular backgrounds.

\vspace{3mm}
\reportcaption{table}{L1000 retrieval performance. Original values underlying Figure 2c.}
\begin{center}\small\renewcommand{\arraystretch}{1.09}\begin{tabular*}{\textwidth}{@{\extracolsep{\fill}}lrrr}\toprule Method & MRR & RRP & Top 1\% (\%) \\ \midrule
\multicolumn{4}{@{}l}{\textbf{M-seen / C-IID}; N = 6,306; queries = 11,085} \\[2pt]
DeltaCell & \underline{0.0347} & \textbf{0.8883} & \underline{20.75} \\
DrugReflector & \textbf{0.0477} & \underline{0.8193} & \textbf{21.76} \\
GPS & 0.0025 & 0.5487 & 2.06 \\
Random & 0.0015 & 0.5000 & 1.01 \\
\addlinespace[4pt]
\multicolumn{4}{@{}l}{\textbf{M-seen / C-OOD}; N = 6,306; queries = 11,755} \\[2pt]
DeltaCell & \underline{0.0280} & \underline{0.8594} & \underline{19.87} \\
DrugReflector & \textbf{0.0449} & \textbf{0.8622} & \textbf{21.27} \\
GPS & 0.0031 & 0.5675 & 2.32 \\
Random & 0.0015 & 0.5000 & 1.01 \\
\addlinespace[4pt]
\multicolumn{4}{@{}l}{\textbf{M-unseen / C-IID}; N = 2,758; queries = 15,492} \\[2pt]
DeltaCell & \textbf{0.0193} & \textbf{0.7829} & \textbf{8.40} \\
DrugReflector & --- & --- & --- \\
GPS & \underline{0.0046} & \underline{0.5412} & \underline{1.50} \\
Random & 0.0031 & 0.5000 & 1.02 \\
\addlinespace[4pt]
\multicolumn{4}{@{}l}{\textbf{M-unseen / C-OOD}; N = 2,758; queries = 2,370} \\[2pt]
DeltaCell & \textbf{0.0153} & \textbf{0.7576} & \textbf{8.40} \\
DrugReflector & --- & --- & --- \\
GPS & \underline{0.0043} & \underline{0.5437} & \underline{1.34} \\
Random & 0.0031 & 0.5000 & 1.02 \\
\addlinespace[4pt]
\bottomrule\end{tabular*}\end{center}
\reporttablenote{MRR and RRP use their original 0--1 scales; top-1\% retrieval is a percentage. N is the number of candidates. Query counts are per fitted seed, not independent biological replicates. Random denotes the exact expectation for the stated library. Bold and underline mark the highest and second-highest unrounded point estimates among displayed methods (random excluded); exact ties share a rank. They do not denote significance. Dashes mark unsupported combinations.

\textbf{DeltaCell uncertainty.} Previously computed simultaneous 95\% bootstrap intervals for MRR, in stratum order: 0.0227--0.0467; 0.0204--0.0356; 0.0101--0.0285; 0.0076--0.0231. These intervals are conditional on the fixed contexts and fitted models; they are distinct from the seed ranges plotted in the figures.}
\clearpage
\subsection{D-spin: molecular retrieval in immune-cell contexts}
\textbf{The immune-adapted DeltaCell instance retrieves training-supported compounds across represented and held-out immune backgrounds} (Fig. 3; Table 3). MRR is 0.1633 in represented backgrounds, 0.1027 in the held-out myeloid context and 0.1843 in the held-out NK context, compared with a random expectation of 0.0191. Top-1\% retrieval reaches 16.62\%, 11.71\% and 20.85\%, respectively. In all three contexts the instance is above the evaluated DrugReflector and GPS implementations on MRR, RRP and top-1\% retrieval.

In the 143-compound unseen library, MRRs are 0.0754, 0.0627 and 0.0584 across the same contexts, compared with 0.0388 for random ranking. DeltaCell exceeded GPS on MRR and RRP in all three contexts and on top-1\% retrieval in two. GPS had higher top-1\% retrieval in the held-out NK context (Table 3).

\begin{figure}[htbp]\centering\includegraphics[width=170mm]{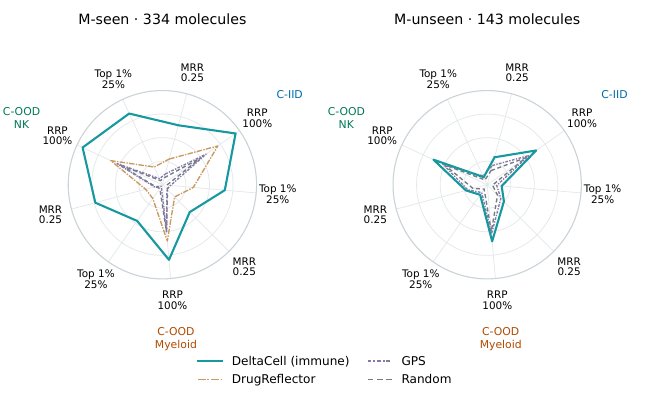}
\caption{Molecular retrieval in D-spin immune-cell contexts. Separate radars show the 334-compound training-supported library and the 143-compound unseen library. Each includes represented backgrounds and held-out myeloid and NK contexts under CD3/CD28 stimulation. Values are means across three fitted seeds. All spokes start at zero; maxima are printed at each spoke and shared by all methods on that spoke. DrugReflector has no supported unseen-compound output. Table 3 gives the unscaled values.}
\end{figure}
\clearpage
\reportcaption{table}{D-spin retrieval performance. Original values underlying Figure 3.}
\begin{center}\small\renewcommand{\arraystretch}{1.09}\begin{tabular*}{\textwidth}{@{\extracolsep{\fill}}lrrr}\toprule Method & MRR & RRP & Top 1\% (\%) \\ \midrule
\multicolumn{4}{@{}l}{\textbf{M-seen / C-IID}; N = 334; queries = 294} \\[2pt]
DeltaCell (immune) & \textbf{0.1633} & \textbf{0.9486} & \textbf{16.62} \\
DrugReflector & \underline{0.0706} & \underline{0.7181} & \underline{8.24} \\
GPS & 0.0294 & 0.5664 & 2.19 \\
Random & 0.0191 & 0.5000 & 1.20 \\
\addlinespace[4pt]
\multicolumn{4}{@{}l}{\textbf{M-seen / C-OOD (myeloid)}; N = 334; queries = 347} \\[2pt]
DeltaCell (immune) & \textbf{0.1027} & \textbf{0.8004} & \textbf{11.71} \\
DrugReflector & \underline{0.0459} & \underline{0.6002} & \underline{4.45} \\
GPS & 0.0171 & 0.5066 & 0.51 \\
Random & 0.0191 & 0.5000 & 1.20 \\
\addlinespace[4pt]
\multicolumn{4}{@{}l}{\textbf{M-seen / C-OOD (NK)}; N = 334; queries = 333} \\[2pt]
DeltaCell (immune) & \textbf{0.1843} & \textbf{0.9347} & \textbf{20.85} \\
DrugReflector & \underline{0.0461} & \underline{0.6049} & \underline{5.19} \\
GPS & 0.0220 & 0.5288 & 1.78 \\
Random & 0.0191 & 0.5000 & 1.20 \\
\addlinespace[4pt]
\multicolumn{4}{@{}l}{\textbf{M-unseen / C-IID}; N = 143; queries = 584} \\[2pt]
DeltaCell (immune) & \textbf{0.0754} & \textbf{0.6343} & \textbf{3.86} \\
DrugReflector & --- & --- & --- \\
GPS & \underline{0.0527} & \underline{0.5404} & \underline{2.52} \\
Random & 0.0388 & 0.5000 & 1.40 \\
\addlinespace[4pt]
\multicolumn{4}{@{}l}{\textbf{M-unseen / C-OOD (myeloid)}; N = 143; queries = 100} \\[2pt]
DeltaCell (immune) & \textbf{0.0627} & \textbf{0.6034} & \textbf{3.26} \\
DrugReflector & --- & --- & --- \\
GPS & \underline{0.0512} & \underline{0.5248} & \underline{2.54} \\
Random & 0.0388 & 0.5000 & 1.40 \\
\addlinespace[4pt]
\multicolumn{4}{@{}l}{\textbf{M-unseen / C-OOD (NK)}; N = 143; queries = 93} \\[2pt]
DeltaCell (immune) & \textbf{0.0584} & \textbf{0.6298} & \underline{2.20} \\
DrugReflector & --- & --- & --- \\
GPS & \underline{0.0532} & \underline{0.5214} & \textbf{2.56} \\
Random & 0.0388 & 0.5000 & 1.40 \\
\addlinespace[4pt]
\bottomrule\end{tabular*}\end{center}
\reporttablenote{MRR and RRP use their original 0--1 scales; top-1\% retrieval is a percentage. N is the number of candidates. Query counts are per fitted seed, not independent biological replicates. Random denotes the exact expectation for the stated library. Bold and underline mark the highest and second-highest unrounded point estimates among displayed methods (random excluded); exact ties share a rank. They do not denote significance. Dashes mark unsupported combinations.

\textbf{DeltaCell uncertainty.} Previously computed simultaneous 95\% bootstrap intervals for MRR, in stratum order: 0.1051--0.2216; 0.0721--0.1333; 0.1433--0.2253; 0.0319--0.1188; 0.0308--0.0946; 0.0297--0.0872. These intervals are conditional on the fixed contexts and fitted models; they are distinct from the seed ranges plotted in the figures.}
\clearpage
\section{Implications for molecular screening}
DeltaCell translates a desired change in cell state into a ranked list of compounds. Retrieval exceeded the library-specific random expectation in three key settings: training-supported interventions across cell-line backgrounds in Tahoe100M, unseen compounds in L1000, and supported interventions across immune-cell contexts in D-spin. For supported compounds in held-out backgrounds, a 1\% shortlist (3, 64 and 4 compounds for the 254-, 6,306- and 334-compound libraries) contained the recorded intervention for 90.32\% of Tahoe100M queries, 19.87\% of L1000 queries and 11.71–20.85\% of D-spin queries.

\textbf{The first intended use is computational triage of chemical candidates before cellular testing.} DeltaCell supplies a cell-state criterion alongside existing chemical, structural and developability criteria, and it can follow library selection or external de novo design, where many candidate structures must be reduced to a practical shortlist. RRP describes movement through the candidate pool; MRR and top-1\% retrieval measure how often the known intervention reaches the leading portion. These are ranking-quality measures; throughput in a deployed pipeline requires its own benchmark.

The second use is phenotypic screening when a target assignment is unavailable. An ordered pair of populations lets the user specify the response of interest directly, complementing target-directed screening such as DrugCLIP and transcriptome-guided approaches such as DrugReflector and GPS \cite{Jia2026DrugCLIP,DeMeo2025DrugReflector,Xing2026GPS}. The operational benefit is a common request: prioritize supplied molecules for this change in this cellular context.

A third, downstream use is target hypothesis generation. Ranked molecules can be interpreted with compound–target annotations, structural interaction evidence or reference perturbation signatures, and DeMAND, RNA fingerprinting and CellNavi provide precedents for relating transcriptional responses to mechanisms or candidate regulators \cite{Woo2015DeMAND,Grabski2026Fingerprint,Wang2025CellNavi}. Combining such evidence with state-guided molecular rankings motivates a separate target-prioritization study; it is not evaluated here.

The retrospective benchmarks measured how often DeltaCell recovered a recorded intervention. The next step is to test prospectively whether its shortlists improve recovery of compounds that elicit a prespecified cellular response.

\end{document}